# Vapor Growth of Lead-Free Inorganic Perovskite Nanowires for near-infrared Optical Lasing

Luyao Shi[1] | Hao Zhang[2] | Xinting Shuai[1]* | Maryam Amiri[1] | Dian Pan[1] | Rohith Narra[2] | Yijun Zhou[1] | Xiang Zhang[1] | Robert Vajtai[1,3] | Claudine Katan[4] | Jacky Even[5] | Aditya Mohite[2,3]* | Pulickel M. Ajayan[1,3]*

[1]Department of Materials Science and NanoEngineering, Rice University, Houston, Texas, USA

[2]Department of Chemical and Biomolecular Engineering, Rice University, Houston, Texas, USA

[3]Advanced Materials Institute, Rice University, Houston, Texas, USA

[4]Univ Rennes, ENSCR, CNRS, ISCR -UMR6226, Rennes F-35000, France

[5]Univ Rennes, INSA Rennes, CNRS, Institut FOTON – UMR6082, Rennes F-35000, France

Luyao Shi and Hao Zhang contributed equally to this work

*Corresponding author. Email: xs10@rice.edu; adm4@rice.edu; ajayan@rice.edu;

## Abstract

One-dimensional metal-halide perovskite nanowires (NW) are attractive for optoelectronic applications because their anisotropic low-dimensional geometry can provide optical confinement, waveguiding, and nanoscale cavity behavior. While lead-based perovskite NWs have been widely synthesized, tin-based perovskite NWs remain comparatively less studied. Here, we report a two-step chemical vapor deposition (CVD) method that enables the direct growth of $CsSnI_{3-x}Br_x$ perovskite NWs on non-epitaxial substrates, including $SiO_2/Si$ and silver mirror coated $SiO_2$. The NWs show room-temperature photoluminescence (PL) centered near 1.33eV, demonstrating near-infrared optical activity. Power-dependent PL measurements conducted under cryogenic conditions demonstrate hot-carrier emission at high excitation densities on $SiO_2/Si$ substrate and lasing near 1.31 eV with threshold as low as around 444 $uJ/cm^2$ and highest Q factor being 408 on protected silver mirrors substrate, with polarization anisotropy tuned by the geometric optical cavity. These findings establish an effective vapor-phase method for growing all inorganic lead-free tin-based perovskite NWs for near-infrared optical applications.

## Introduction

Metal-halide perovskites have emerged as promising materials for next-generation solar cells because of their strong optical absorption and favorable charge-transport properties. Besides, their efficient radiative recombination and optical gain also make them attractive for light-emitting applications, including light-emitting diodes (LEDs) and lasers, because of their strong optical absorption, tunable bandgaps and favorable optoelectronic properties.[1–5] Beyond conventional thin films, reducing these materials to 1D NW structures provides additional opportunities for spatially confining electron and hole pairs, controlling light-matter interactions and carrier transport.[6–8] Light can propagate along the NW axis and undergo repeated reflections between two end facets, forming a Fabry-Perot cavity that provides optical feedback for lasing. An individual perovskite NW can therefore function as a gain medium, making these structures promising for compact light sources and integrated photonic devices.[4,9,10]

Lead(Pb)-based perovskite NWs have been synthesized through both solution- and vapor-phase methods and have demonstrated applications including photodetector and lasers.[11–13] Compared with solution-based synthesis, vapor-phase growth eliminates the need for solvents during growth and produces higher crystalline quality and lower defect density NWs.[9,14] Beyond Pb-based perovskites, tin(Sn)-based perovskites have attracted considerable interest owing to their narrow bandgaps and near-infrared optical response, making them promising candidates for near-infrared optical response.[15–17]

Compared with Pb-based systems, the controlled synthesis of Sn-based perovskite NWs remains less explored and much of the broader development of Sn-based perovskites has focused on thin films and solution-based processing.[18] Vapor-phase growth of aligned $CsSnX_3$ NW has been demonstrated on crystalline substrates by using pre-melted $CsSnX_3$ ingot.[19] Developing a vapor-phase synthesis of Sn-based perovskite NW without relying on epitaxial substrates or directly using the precursor therefore remains largely unexplored. A two-step CVD synthesis of Pb-free $Cs_3Sb_2Br_9$ microplates has previously been reported, in which the two precursors were introduced sequentially.[20]

Here, we report an ambient-pressure, two-step CVD process for the direct growth of Sn-based perovskite NWs through sequential introduction of CsBr and $SnI_2$, without catalyst, additional precursor preparation, and post-growth annealing. Growth on $SiO_2$/Si, distributed Bragg reflector (DBR)-coated glass, and protected silver mirrors with a coating of $SiO_2$ ($SiO_2$/Ag) demonstrate the applicability of this approach to diverse non-epitaxial surfaces. Based on the observed morphological evolution, we propose a growth mechanism in which CsBr-containing deposits formed during Step I provide preferential sites for subsequent reaction with $SnI_2$. Step II showed an early-stage Ostwald ripening like growth behavior followed by NW elongation growth in later growth stage. Power-dependent PL measurement under cryogenic conditions reveals hot-carrier emission at high excitation densities on NWs grown on $SiO_2$/Si and lasing behavior on NWs grown on $SiO_2$/Ag with lasing threshold as low as around 444uJ/$cm^2$ and a Q factor as high as 408. These results establish a sequential vapor-phase route to Sn-based perovskite NWs growth in various non-epitaxial substrates and highlight their potential for near-infrared light-emitting applications.

## Results & Discussion

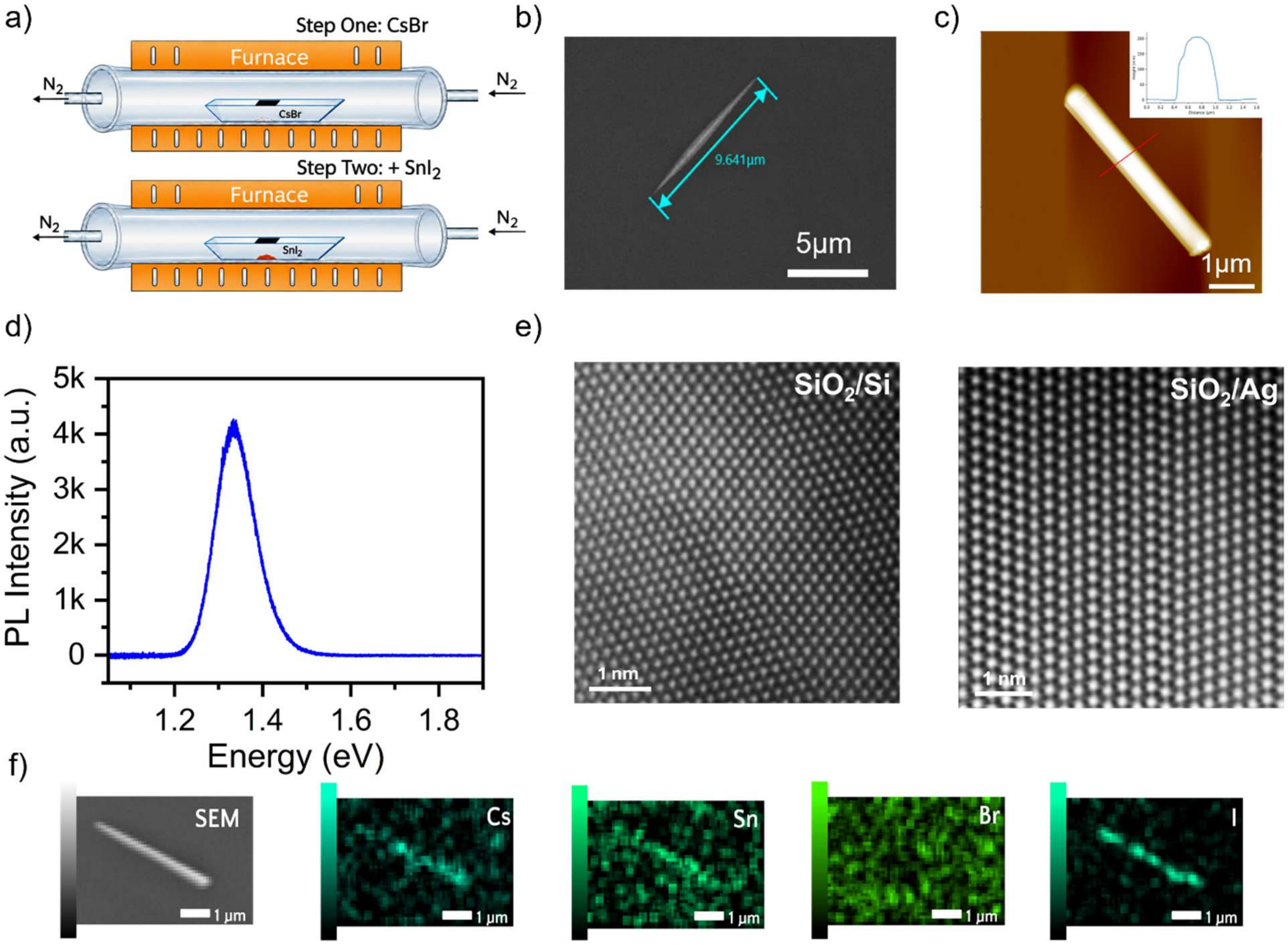

**Fig. 1 Synthesis and characterization of Sn-based perovskite NWs grown by two-step CVD. | a.** Illustration of the two- step CVD set up **b.** SEM image of a representative NW grown on $SiO_2$/Si, with a length of approximately 9.6 µm. **c.** Atomic Force Microscopy (AFM) image single NW with height profile inserted **d.** Room temperature (RT) PL on $SiO_2$/Si substrate of a representative NW **e.** High-resolution transmission electron microscopy (HRTEM) images of NWs grown on protected-silver mirror (left) and $SiO_2$/Si (right) substrates. **f.** Energy-Dispersive X-ray Spectroscopy (EDX) images of NW with I, Br, Sn, Cs elemental mapping.

In this study, Sn-based perovskite NWs were grown using a two-step CVD process in a single-zone furnace equipped with a 1-inch quartz tube, with $N_2$ as the carrier gas at ambient pressure. The schematic of this two-step growth is shown in Fig. 1a. The substrates investigated included $SiO_2$/Si, DBR-coated glass, and $SiO_2$/Ag with 100 nm of $SiO_2$ overcoat. In each step, the substrate was positioned directly above the precursor in a crucible boat, with its growth surface facing downward. Precursors were added sequentially in two-step without any catalyst. Specifically, CsBr was deposited during Step I, after which the substrate was introduced to $SnI_2$ in a fresh crucible boat of the same dimensions during Step II. The substrate configuration was maintained between steps, while the temperature profile and carrier-gas flow rate were adjusted for each stage (see details in Method). NWs were obtained after Step II without additional post-growth processing. NWs were successfully synthesized on non-epitaxial substrates including $SiO_2$/ Si, DBR-coated glass, and $SiO_2$/Ag, we will discuss this in later section. The resulting NWs on $SiO_2$/ Si were characterized using SEM, AFM, and EDX. Fig.1b shows a representative NW approximately 9.6 μm in length, while Fig.1c shows AFM image and corresponding height profile (inserted) characterizes a NW’s morphology showing height approximately around 200nm**.** High-resolution transmission electron microscopy (HRTEM) images of NWs grown on $SiO_2$/Si and $SiO_2$/Ag (Fig. 1e) reveal locally ordered atomic arrangements, indicating crystalline regions within the NWs. The observed lattice patterns differ between the two samples, potentially reflecting different crystallographic orientations. As the imaged lattice planes have not been definitively identified, these differences cannot be directly attributed to lattice strain. The room-temperature photoluminescence (PL) spectrum of a representative NW grown on $SiO_2$/Si (Fig. 1d) exhibits a prominent emission peak near 1.33 eV. This emission energy is close to the previously reported PL peak of approximately 1.31 eV for $CsSnI_3$, rather than the higher-energy emission associated with Br-containing $CsSnI_2Br$.[21] suggesting an iodide-rich composition. Consistent with this interpretation, SEM-EDX and cross-sectional STEM-EDX elemental maps (Fig. 1f and Fig. S1, respectively) show Cs, Sn, and I signals associated with the NW region, with comparatively weak Br signals. The limited Br incorporation despite the use of CsBr during Step I may result from halide exchange or redistribution during subsequent $SnI_2$ exposure,[22–24] although the exact reaction pathway remains unclear. Together, the PL and EDX results support the formation of iodide-rich tin-halide perovskite NWs.

## Proposed Nanowire growth mechanism

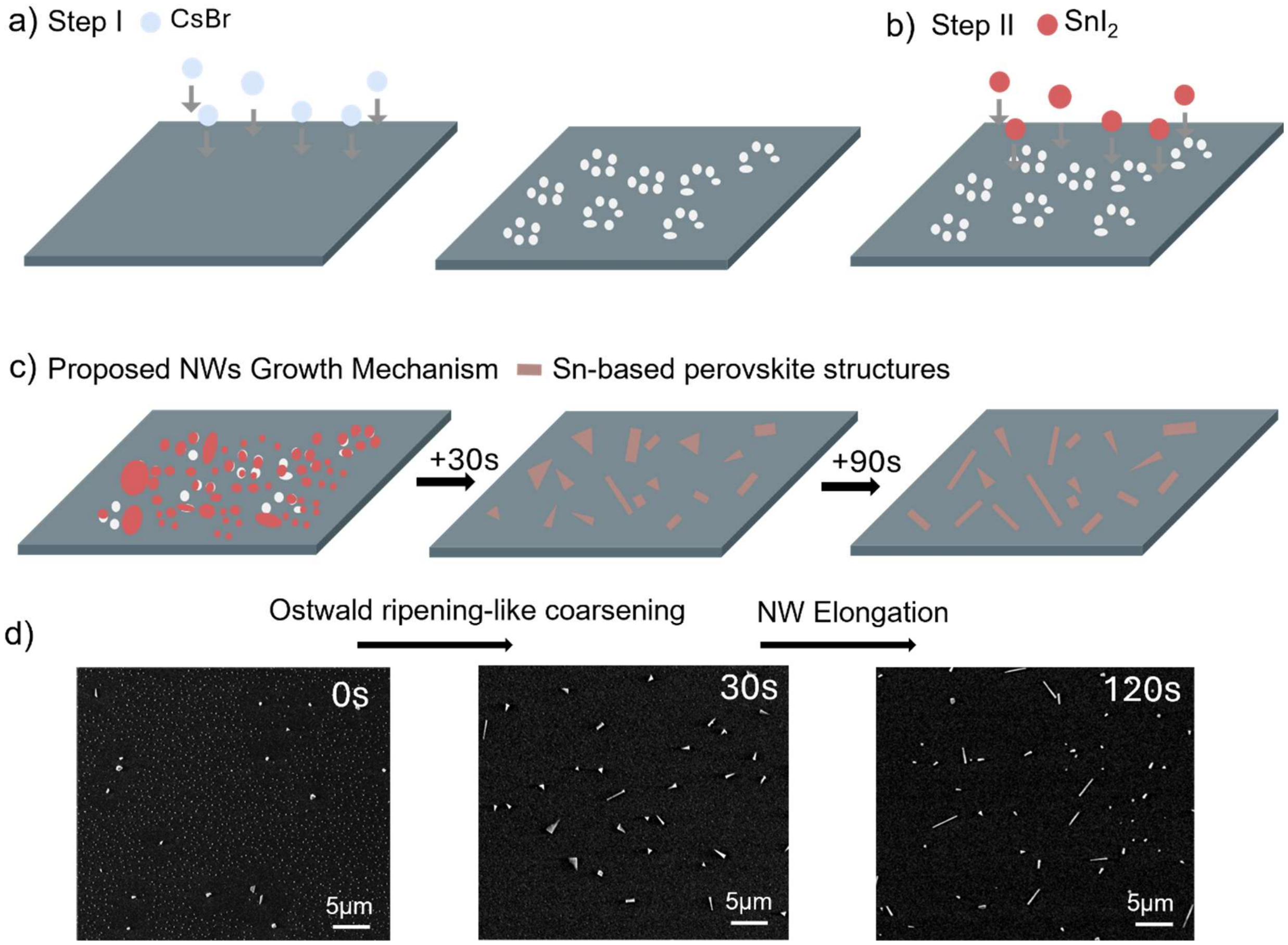

**Fig. 2 Time-dependent morphological evolution and proposed growth mechanism of Sn-based perovskite NWs during two-step CVD growth. | a.** Schematic illustration of CsBr deposition and nucleation sites during Step I. **b.** Introduction of $SnI_2$ vapor during Step II. **c.** Proposed NW growth mechanism involving Ostwald ripening-like coarsening followed by elongation. **d.** SEM images showing the morphological evolution of structures grown on $SiO_2$/Si at Step II reaction times of 0 s, 30 s, and 120 s. For clarity, the growth surface is illustrated facing upward, although the substrate is positioned face-down during the CVD process.

Initial attempts using a conventional one-step CVD process,[25,26] in which CsBr and $SnI_2$ precursors were mixed and introduced simultaneously, did not produce well defined nanostructures. Instead, large and rounded agglomerates with poorly defined surfaces were observed on the substrate (Fig.S2) Some agglomerates showed elongated protrusions extending from the central structure, but no distinct NWs, nanoplates or continuous film-like morphology was observed. The difficulty of obtaining controlled growth through the one-step process may arise from the significant melting points difference of the two precursors. The melting point for CsBr is approximately 636 °C and $SnI_2$ is 320 °C, thus using a single reaction temperature may lead to substantially different vaporization and transport behaviors of the two precursors. To address this limitation, we introduced a sequential two-step CVD process to separate the initial CsBr deposition and subsequent $SnI_2$ deposition and reaction. In Step I, CsBr was introduced at a furnace temperature of approximately 530°C, following the reported CsBr deposition temperature for the two-step synthesis of $Cs_3Sb_2Br_9$ microplates. SEM images and EDX elemental maps of the Step-I deposits are shown in Fig. S3a and b, respectively. In Step II, the substrate with CsBr deposited is exposed to $SnI_2$ at an optimized furnace temperature of approximately 250 °C. NWs formed directly after Step II (S3a), without additional post-growth annealing compared to microplate synthesis.[20] Precursor source loading did not strictly follow a stoichiometric ratio, as precursor delivery and incorporation depend on evaporation, gas-phase transport, and surface reaction. For subsequent growth experiments, approximately 5 mg of CsBr and 3.7 mg of $SnI_2$ were used in Steps I and II respectively. Carrier-gas flow may also remove precursor vapor from the growth region before incorporation, potentially contributing to the required $SnI_2$ source loading.

Based on the morphological evolution observed during the two-step CVD process, we proposed a self-mediated NW growth mechanism as illustrated in Fig.2c. During Step I, CsBr is deposited onto the substrate, forming nanostructures that potentially serve as nucleation sites for subsequent NW growth (Fig. 2a). During Step II, $SnI_2$ transported by the $N_2$ carrier gas is introduced to the substrate (Fig. 2b), where it is proposed to react with the pre-existing Cs-containing deposits. Because NWs are obtained on amorphous $SiO_2$ surfaces and exhibit random in-plane orientations, their formation does not appear to require substrate-directed epitaxy. Instead, the Step-I deposits are proposed to provide preferential sites for subsequent reaction and NW formation.

To investigate the growth mechanism, time-dependent experiments were conducted during Step II with holding times ranging from 0 to 120 s. Based on the morphological evolution observed in the SEM images (Fig. 2d), we propose two successive growth regimes: initial Ostwald ripening-like coarsening followed by anisotropic NW elongation, as schematically illustrated in Fig. 2c. Ostwald ripening is a coarsening process in which smaller structures lose material that is subsequently transported and incorporated into larger structures, reducing the overall interfacial energy of the system.[23] Between 0 and 30 s, the density of small particulate structures decreases substantially, accompanied by the emergence of larger, triangular, and short elongated structures. This morphological evolution is consistent with Ostwald ripening-like coarsening. Ostwald ripening and coalescence have previously been demonstrated as mechanisms contributing to NW formation.[24] From 30 to 120 s, the NW population appears relatively unchanged, while the elongated structures become longer. These observations suggest that Ostwald ripening-like coarsening, if present, is primarily associated with the early stage of NW formation, whereas subsequent growth is dominated by anisotropic elongation, potentially sustained by continued incorporation of vapor-phase precursors.

At longer reaction times, we propose that NW elongation proceeds through continued incorporation of vapor-phase precursor species and anisotropic growth from the established nuclei. A similar nucleus-to-NW evolution has been reported for vapor-phase-grown Ruddlesden–Popper perovskites, where three-dimensional nuclei form initially and subsequently elongate into NWs through a process attributed to temperature-dependent surface diffusion.[27] In our system, the strong dependence of NW morphology on $N_2$ carrier-gas flow suggests that vapor-phase mass transport plays an important role in the subsequent elongation stage, potentially by altering precursor transport and flux near the growth sites. Taken together, these observations support a proposed growth sequence consisting of Step-I nucleation, early-stage coarsening, and subsequent anisotropic vapor-phase NW elongation.

The $N_2$ carrier-gas flow rate during Step II strongly influenced the morphology of structures grown on $SiO_2$/Si. At a low flow rate of 150 sccm, numerous small features became visible under optical microscopy following Step II, whereas no well-defined NWs were observed (Fig. S4a). At 450 sccm, small particles remained dominant, although a few isolated, short, elongated structures were observed (Fig. S4b). In contrast, increasing the flow rate to 650 sccm promoted the formation of well-defined NWs (Fig. S4c), suggesting that higher carrier-gas flow favors anisotropic growth under the conditions examined. The strong dependence of morphology on $N_2$ flow suggests that gas-phase mass transport during $SnI_2$ exposure plays an important role in NWs formation. In our substrate-face-down CVD set up, a confined local region for precursor transport might be created with the substrate and crucible. Menzel et al. also showed that increasing carrier-gas flow can reduce the concentration of growth species through faster removal from the reactor.[28] These transport effects also make it difficult to infer the local precursor ratio at the growth surface from the nominal precursor loadings. We therefore hypothesize that, at 650 sccm, the transport conditions may limit excessive precursor accumulation and favor anisotropic NW growth, although further measurements are needed to establish this mechanism.

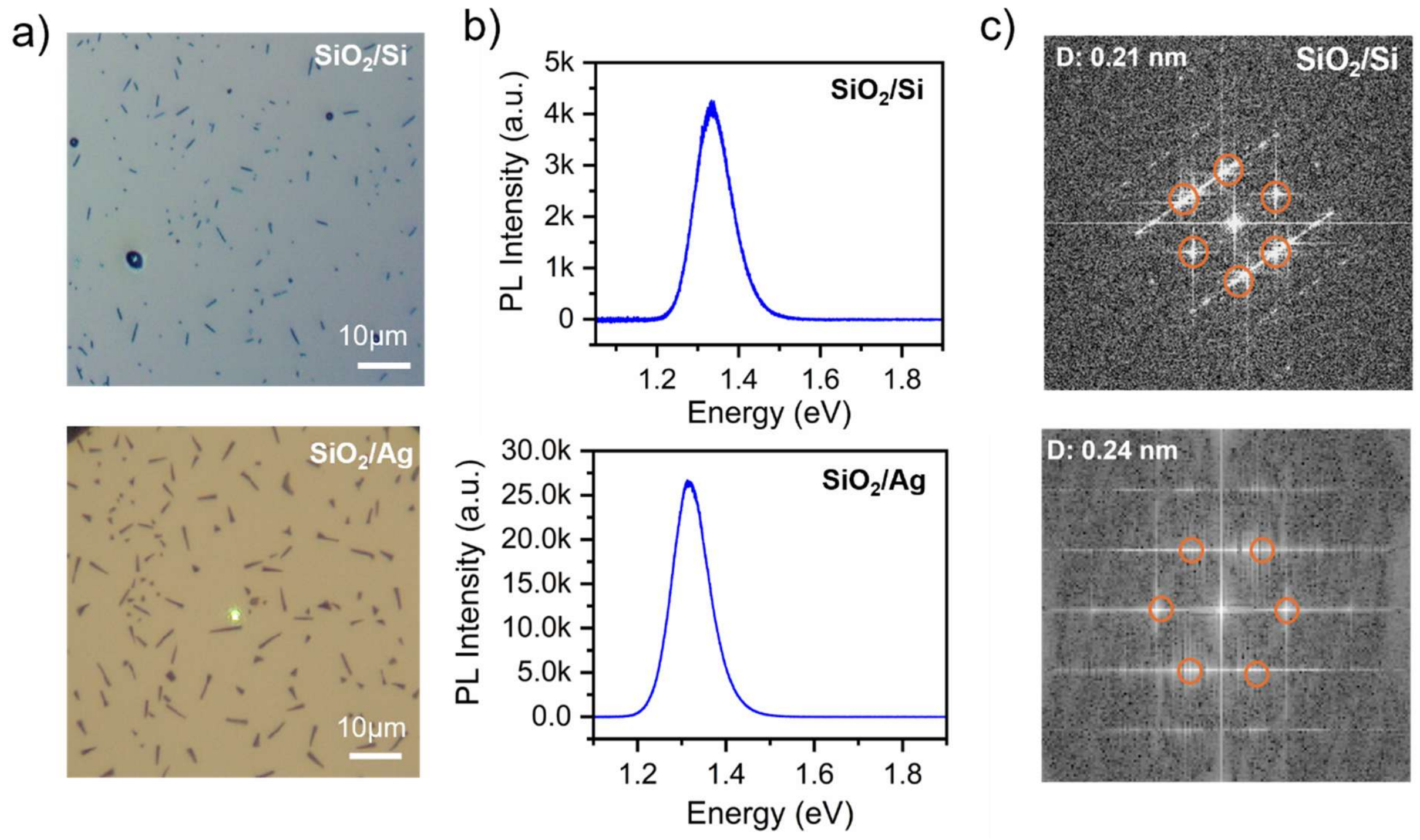

**Fig. 3 Characterization on versatile substrates. | a.** Optical Microscopy images of NWs grown on $SiO_2$/Si (top) and $SiO_2$/Ag (bottom). **b.** Room-temperature PL spectra showing near-infrared emission from a single NW on $SiO_2$/Si (top) and $SiO_2$/Ag (bottom). **c.** Fast Fourier transform (FFT) patterns obtained from HRTEM images of NWs grown on $SiO_2$/Si (top) and $SiO_2$/Ag (bottom).

To investigate the applicability of the two-step CVD process to non-epitaxial substrates, Sn-based perovskite NWs were synthesized on $SiO_2$/Si, $SiO_2$/Ag, and DBR-coated glass substrates. Although $SiO_2$/Ag contains a crystalline Ag layer, its $SiO_2$ protective overcoat separates the NWs from the underlying metal. Thus, NW formation on $SiO_2$/Si and $SiO_2$/Ag demonstrates that growth can occur on $SiO_2$-based surfaces without requiring direct epitaxial alignment with a crystalline substrate. These substrates enable NW growth without relying on a crystalline substrate template for epitaxial alignment. Optical microscopy images (Fig. 3a) reveal NW formation on both $SiO_2$/Si and $SiO_2$/Ag, with the latter exhibiting a higher apparent NW density and generally longer structures. NW formation was also observed on DBR-coated glass, as shown in Fig. S5a. These results demonstrate the applicability of the two-step CVD approach to different non-epitaxial substrates.

Room-temperature PL spectra (Fig. 3b) show near-infrared emission from NWs on both $SiO_2$/Si and $SiO_2$/Ag, with emission peaks in a similar energy range near 1.3 eV. Gaussian fitting yields full widths at half maximum (FWHM) of 0.091 eV for NWs on $SiO_2$/Si and 0.084 eV for NWs on $SiO_2$/Ag. The slightly narrower emission linewidth on $SiO_2$/Ag may reflect differences in the local optical environment or emission broadening mechanisms, although this difference alone does not establish differences in crystalline quality or defect density. NWs grown on DBR-coated glass also exhibit near-infrared PL emission (Fig. S5b), further supporting the optical activity of NWs synthesized on different substrates.

Fast Fourier transform (FFT) patterns obtained from HRTEM images of NWs grown on $SiO_2$/Si and $SiO_2$/Ag (Fig. 3c) exhibit discrete diffraction spots, supporting the presence of locally ordered crystalline regions. The $SiO_2$/Si sample exhibits additional diffraction peaks compared with the $SiO_2$/Ag sample, potentially indicating multiple crystallographic orientations or domains within the analyzed region. The measured lattice spacings are approximately 0.21 nm for $SiO_2$/Si and 0.24 nm for $SiO_2$/Ag. However, these values cannot be directly compared to evaluate lattice strain without identifying the corresponding crystallographic planes. Further crystallographic analysis is required to determine the origin of the observed diffraction differences.

Together, these results demonstrate that the two-step CVD process enables the growth of tin-based perovskite NWs on multiple non-epitaxial substrates while maintaining near-infrared emission. This substrate versatility highlights the potential of the synthesis approach for integration with different optical platforms, including reflective mirrors and DBR structures.

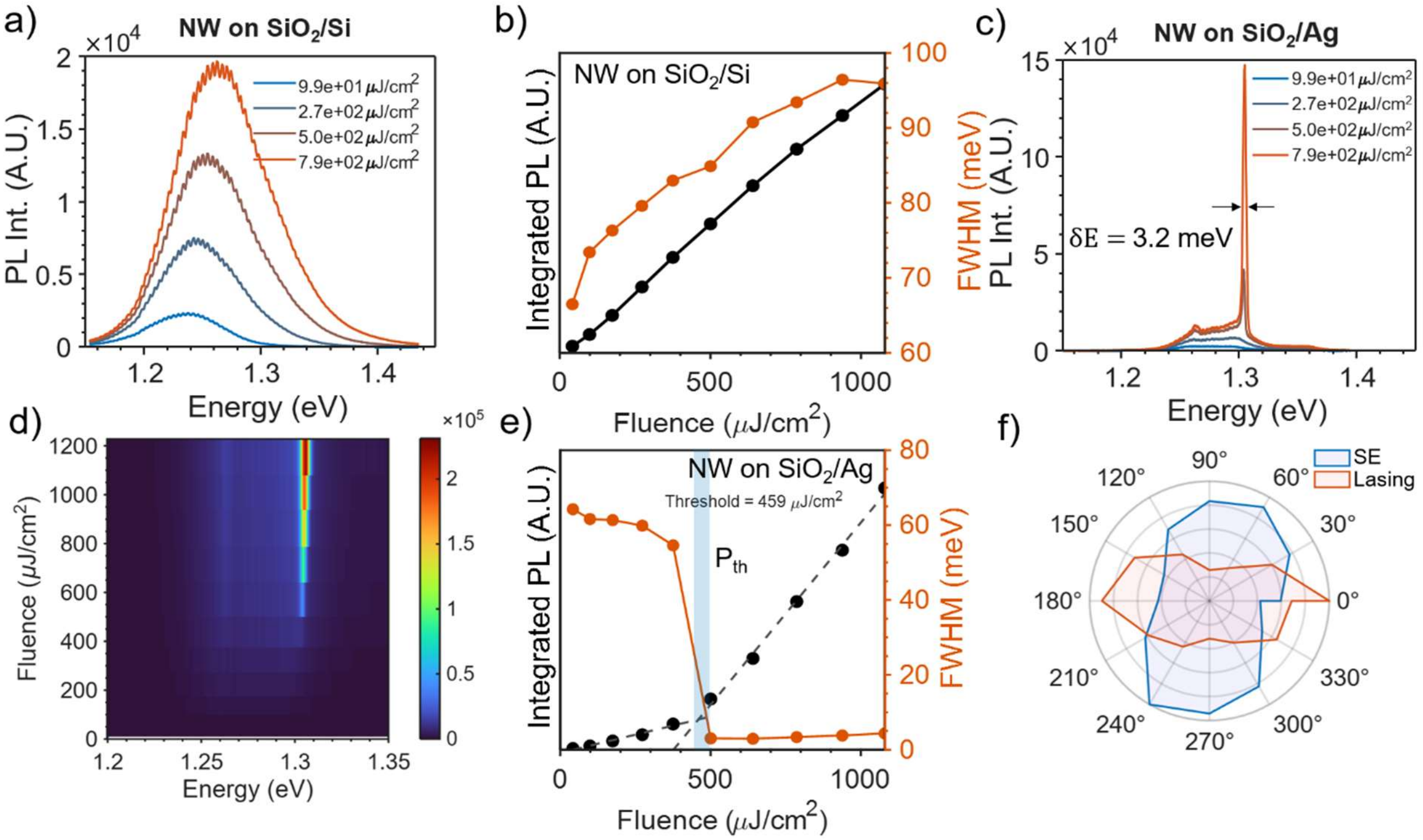

**Fig. 4 Cryogenic emission and lasing characteristics of NWs. | a.** Fluence-dependent PL of NW on $SiO_2$/Si substrate. **b.** Integrated PL intensity and FWHM of NW on $SiO_2$/Si as a function of pump fluence. **c.** Fluence-dependent PL of NW on $SiO_2$/Ag substrate. The FWHM of the lasing peak at 790 $\mu J/cm^2$ is 3.2 meV, corresponding to Q factor of ~ 408. **d.** 2D pseudo-color plot of PL spectra of NW on $SiO_2$/Ag as a function of pump fluence. **e.** Integrated PL intensity and FWHM of NW as a function of pump fluence. Dashed lines indicate the linear fitting curves, while the

shaded blue area indicates the estimated threshold of 460 $\mu J/cm^2$. **f.** Polar plot of integrated PL intensity of spontaneous emission (SE) and lasing peak as a function of detection polarization angle. 0 deg is parallel to the NW length while 90 deg is perpendicular to the NW.

## Emission and lasing properties from NWs.

To investigate the intrinsic optical properties of NWs deposited on different substrates, we have compared the emission the lasing properties of NWs at cryogenic temperatures. NWs grown on both $SiO_2$/Si substrate as well as protected silver substrates are being compared.

At T = 6.4 K, PL spectra of two representative NWs on $SiO_2$/Si and $SiO_2$/Ag are displayed in Fig. 4a and Fig. 4c, respectively. At low excitation fluence, both NWs exhibit strong NIR emission with PL centered at 1.24 eV and 1.26 eV, consistent with the reports of $CsSnI_3$ perovskite at similar temperature range.[29] For NW on $SiO_2$/Si, a progressive blueshift and broadening of the PL is observed (Fig. 4a and Fig. 4b). Such behavior is similarly reported in tin perovskites and is attributed hot carrier emission and dynamic band filling.[30] The PL intensity scales linearly with excitation density up to ~ 1000 $\mu J/cm^2$, suggesting the origin of radiative excitonic recombination. At high excitation densities, the slope of the fluence-dependence PL becomes sublinear, as displayed in Supplementary, attributed to the saturation of PL as a result of increased nonradiative loss from non-linear Auger recombination.

In sharp contrast to the NWs on $SiO_2$/Si where no lasing effect is observed, NWs grown on the $SiO_2$/Ag substrate experiences an extra narrow peak at 1.31 eV with increasing pump fluence, as shown in Fig. 4c. Such transition shows a clear threshold behavior emerging near 500 $\mu J/cm^2$, and become more pronounced and dominant over the spontaneous emission background with increasing fluence (Fig. 4d). At 790 $\mu J/cm^2$, the emission linewidth has been reduced to a full width at half-maximum (FWHM) of 3.2 meV, corresponding to a cavity Q factor of ~ 408. Fig. 4e plots the pump fluence dependence of the integrated PL intensity, as well as the evolution of PL FWHM. The combination of superliner dependence of emission output, and spectral narrowing collectively suggest the lasing behavior of the NW on $SiO_2$/Ag. We estimate the threshold fluence to be 460 $\mu J/cm^2$, determined by the intersection of linear fits in light-in-light-out (L-L) plot from SE and lasing regimes from Fig. 4e. A gradual broadening and blue shifting have also been detected, which suggests the activation of multi-exciton states at higher excitation fluence. The Q factor is estimated to be 406. Besides, the lasing emission has exhibited a clear linear polarization dependence. As shown in Fig. 4f, the spontaneous emission peak shows polarization dependence with maximum intensity with polarization along the NW length. Such behavior is generally observed in low-dimensional semiconductors and can be interpreted by the anisotropic dielectric response of NW. Interestingly, the lasing emission shows an anti-correlated polarization dependence, with preferred polarization orthogonal to the NW length. This suggest the waveguide mode that the lasing cavity is coupling to is mostly transverse-electric-like, with preferred electric along the width of the NW.[19]

Two possible mechanisms are proposed that may account for the different photo-physical behaviors of NWs on $SiO_2$/Si and $SiO_2$/Ag, where lasing is observed only on the latter under the investigated excitation regimes. First possibility is the substrate-dependent growth mechanism which leads to differences in NW crystalline quality. The smoother $SiO_2$/Ag surface could favor the deposition of NWs with fewer defect densities and smoother facets, resulting in lower nonradiative recombination loss and optical scattering losses. The second possibility is the low optical cavity loss due to the high NIR reflectivity of the NW/Ag interface, which would reduce the optical leakage and provide enhanced field confinement, potentially lowering the lasing threshold.

## Experimental Method

Cesium bromide (CsBr, 99.9%, Sigma-Aldrich) and tin (II) iodide ($SnI_2$, 99+%, Thermo Fisher Scientific) were used as precursors. The substrates included p-type, boron-doped Si(100) wafers with a 300 nm $SiO_2$ layer (University Wafer), distributed Bragg reflector (DBR)-coated glass (fabricated using e beam evaporator with alternating layers of SiO2/$TiO_2$) and commercial protected-silver mirrors (PFR14-P02, Thorlabs) with an approximately 100 nm $SiO_2$ protective overcoat. All substrates were cut into approximately 1.5 × 1.25 $cm^2$ pieces and cleaned by ultrasonication in acetone and isopropyl alcohol (IPA), followed by drying under $N_2$ flow.

NWs were synthesized using a two-step CVD process in a single-zone tube furnace equipped with a 1-inch quartz tube at atmospheric pressure. In each growth step, the precursor was placed in a crucible boat, and the substrate was positioned directly above the precursor with its growth surface facing downward (Fig. 1a). Prior to heating, the quartz tube was purged with $N_2$ at 650 sccm for 15 min to displace ambient air and establish a nitrogen atmosphere.

In Step I, approximately 5 mg of CsBr was placed directly beneath the substrate. Following the $N_2$ purge, the carrier-gas flow rate was reduced to 150 sccm. The furnace temperature was ramped from 100 to 530 °C over 10 min and maintained at 530 °C for 1 min. The furnace was then immediately shut down and partially opened, and an external fan was used to accelerate cooling. The $N_2$ flow rate was maintained at 150 sccm throughout cooling.

After cooling, the substrate was removed from the furnace and transferred to a fresh crucible boat of the same dimensions containing approximately 3 mg of $SnI_2$. The CsBr-deposited substrate was repositioned above the $SnI_2$ precursor using the same face-down configuration. The quartz tube was again purged with $N_2$ at 650 sccm for 15 min prior to heating. In Step II, the $N_2$ flow rate was maintained at 650 sccm, while the furnace temperature was ramped from 100 to 250 °C over 5 min and maintained at 250 °C for 1 min. The furnace was then immediately shut down and cooled using the same fan-assisted procedure, with the $N_2$ flow rate reduced to 150 sccm during cooling. No additional post-growth annealing was performed.

NWs were synthesized using a two-step CVD process in a single-zone tube furnace at atmospheric pressure. In each growth step, the precursor was placed in a crucible boat, and the substrate was positioned directly above the precursor with the growth surface facing downward (Fig.1a). Prior to heating, the tube was purged with $N_2$ at 650 sccm for 15 min to displace ambient air and establish inert gas atmosphere.

## Cryogenic photoluminescence measurements

The cryo-temperature PL spectroscopy was measured based on a lab-built confocal microscopy system. The sample was kept under vacuum ($10^{-4}$ to $10^{-5}$ torr) in a closed-cycle cryostat (Advanced Research Systems) and maintained at cryogenic temperature (T = 6.4 K; Lakeshore). The NWs were photo-excited using a supercontinuum picosecond-pulsed laser (repetition rate 78MHz, NKT Photonics) with wavelength spectrally filtered by an acoustic optical tunable modulator selected at 595 nm. The laser was focused onto the sample through a 50x objective (0.65 NA) with ~ 1.2 um beam size, yielding an excitation fluence ranging 10 – 2000 $\mu J/cm^2$. The PL data was collected by a spectrograph (Andor Kymera 328i, grating 400 lines/mm) and a CCD camera (iDus 416, Andor). For polarization-dependent PL measurements, the excitation polarization as fixed while the detection polarization was selectively collected by adding an achromatic half-wave plate (Thorlabs) and a linear polarizer (Newport) in the detection path before the spectrograph entrance slit. The transmission axis of linear polarizer was fixed at the angle perpendicular to the excitation polarization, allowing the same polarization of transmitted PL entering into the spectrometer, minimizing unwanted polarization induced by the grating and spectrograph. The half-wave plate was rotated from 0 to 180 degrees with 15 degrees increment, and PL was acquired at each angular position. The integrated PL of the lasing and SE peak was plotted as a function of detection polarization angle (twice the half-wave plate angle) to resolve the polarization anisotropy of the emission.

## Conclusion

In this work, we developed an atmospheric-pressure, two-step CVD method for the direct growth of lead-free tin-based perovskite NWs on $SiO_2$/Si, DBR-coated glass, and $SiO_2$/Ag without catalysts or post-growth annealing. Sequential introduction of CsBr and $SnI_2$ enabled NW formation on non-epitaxial surfaces, with carrier-gas flow strongly influencing morphology. Time-dependent observations support a proposed growth sequence involving nucleation at Step-I deposits, early-stage coarsening, and subsequent anisotropic elongation. The NWs exhibited room-temperature near-infrared PL near 1.3 eV and substrate-dependent emission behavior under cryogenic excitation. NWs on $SiO_2$/Ag demonstrated polarized lasing, with thresholds as low as 444 $\mu J/cm^2$ and Q factors reaching 408 across the NWs measured. These findings establish a sequential vapor-phase route to tin-based perovskite NWs on diverse non-epitaxial substrates and highlight their potential for integration into lead-free near-infrared photonic platforms.

## Acknowledgements

J.E. acknowledges support from the Institut Universitaire de France.

Reference:

1. Chung, I., Lee, B., He, J., Chang, R. P. H. & Kanatzidis, M. G. All-solid-state dye-sensitized solar cells with high efficiency. *Nat. 2012 4857399* **485**, 486–489 (2012).

2. Byranvand, M. M., Zuo, W., Imani, R., Pazoki, M. & Saliba, M. Tin-based halide perovskite materials: properties and applications. *Chem. Sci.* **13**, 6766–6781 (2022).

3. Shang, Q. *et al.* Enhanced Optical Absorption and Slowed Light of Reduced-DimensionalCsPbBr3 Nanowire Crystal by Exciton–Polariton. *Nano Lett.* **20**, 1023–1032 (2020).

4. Wang, X. *et al.* High-QualityIn-Plane Aligned CsPbX3 PerovskiteNanowire Lasers with Composition-Dependent Strong Exciton–PhotonCoupling. *ACS Nano* **12**, 6170–6178 (2018).

5. Kuan, C. H. *et al.* Quadruple-Cation Wide-Bandgap Mixed-Halide Tin PerovskiteSolar Cells. *ACS Energy Lett.* **9**, 2351–2357 (2024).

6. Yang, P. Semiconductor nanowire, what’s next II? *Next Mater.* **1**, 100014 (2023).

7. Güniat, L., Caroff, P. & Fontcuberta I Morral, A. Vapor Phase Growth of Semiconductor Nanowires: KeyDevelopments and Open Questions. *Chem. Rev.* **119**, 8958–8971 (2019).

8. Horváth, E. *et al.* Nanowires of Methylammonium Lead Iodide (CH3NH3PbI3) Prepared by Low Temperature Solution-MediatedCrystallization. *Nano Lett.* **14**, 6761–6766 (2014).

9. Xing, J. *et al.* Vapor Phase Synthesis of Organometal Halide PerovskiteNanowires for Tunable Room-Temperature Nanolasers. *Nano Lett.* **15**, 4571–4577 (2015).

10. Park, K. *et al.* Light–Matter Interactions in Cesium Lead HalidePerovskite Nanowire Lasers. *J. Phys. Chem. Lett.* **7**, 3703–3710 (2016).

11. Magubane, S. S. *et al.* Sequential ChemicalVapor Deposition of Two-DimensionalSn–Pb Compound Perovskite Thin Films and Its Exciton Transport. *ACS Appl. Electron. Mater.* **5**, 5352–5361 (2023).

12. Hossain, M. K. *et al.* Mechanism of non-catalytic chemical vapor deposition growth of all-inorganic CsPbX3 (X = Br, Cl) nanowires. *J. Mater. Chem. C* **9**, 3229–3238 (2021).

13. Han, Z. *et al.* Uniform phase distribution of wide bandgap perovskite for high-performance perovskite-silicon tandem solar cells. *Nat. Commun. 2025 161* **16**, 11470-

(2025).

14. Meng, Y. *et al.* DirectVapor–Liquid–Solid Synthesisof All-Inorganic Perovskite Nanowires for High-Performance Electronicsand Optoelectronics. *ACS Nano* **13**, 6060–6070 (2019).

15. Yadav, P., Sah, A., Ewald, C. N. & Kim, S. EmergingVapor-Phase Growth Methods for Halide PerovskiteThin Films and Nanostructures. *ACS Mater. Au* **6**, 57–71 (2026).

16. Weiß, A. *et al.* Atomic LayerDeposition and Pulsed Chemical VaporDeposition of SnI2 and CsSnI3. *Chem. Mater.* **35**, 8722–8732 (2023).

17. Shuai, X. *et al.* Vapor Growth of All-Inorganic 2D Ruddlesden-Popper Lead- and Tin-Based Perovskites. *ACS Appl. Mater. Interfaces* **16**, 46560–46569 (2024).

18. Zhu, H. *et al.* Fabrication of high-performance tin halide perovskite thin-film transistors via chemical solution-based composition engineering. *Nat. Protoc. 2025 207* **20**, 1915–1929 (2025).

19. Zhu, H. *et al.* Lead halide perovskite nanowire lasers with low lasing thresholds and high quality factors. *Nat. Mater. 2014 146* **14**, 636–642 (2015).

20. Shil, S. K. *et al.* Two-Step Chemical Vapor Deposition-Synthesized Lead-FreeAll-Inorganic Cs3Sb2Br9 PerovskiteMicroplates for Optoelectronic Applications. *ACS Appl. Mater. Interfaces* **13**, 35930–35940 (2021).

21. Peedikakkandy, L. & Bhargava, P. Composition dependent optical, structural and photoluminescence characteristics of cesium tin halide perovskites. *RSC Adv.* **6**, 19857–19860 (2016).

22. Li, G., Ho, J. Y. L., Wong, M. & Kwok, H. S. Reversible Anion Exchange Reaction in Solid HalidePerovskites and Its Implication in Photovoltaics. *J. Phys. Chem. C* **119**, 26883–26888 (2015).

23. Smith, I. C., Smith, M. D., Jaffe, A., Lin, Y. & Karunadasa, H. I. Between the Sheets: Postsynthetic Transformationsin Hybrid Perovskites. *Chem. Mater.* **29**, 1868–1884 (2017).

24. Solis-Ibarra, D., Smith, I. C. & Karunadasa, H. I. Post-synthetic halide conversion and selective halogen capture in hybrid perovskites. *Chem. Sci.* **6**, 4054–4059 (2015).

25. Guo, P. *et al.* CsPbBr3 nanowires based photodetectors for encrypted communication. *J. Alloys Compd.* **1068**, 188527 (2026).

26. Ham, A., Kim, T. S., Kang, M., Cho, H. & Kang, K. Strategies for chemical vapor deposition of two-dimensional organic-inorganic halide perovskites. *iScience* **24**, 103486 (2021).

27. Yadav, P. *et al.* Morphology-Controlled Vapor-Phase Nanowire Growthwith Ruddlesden–Popper Lead Bromide Perovskite. *Chem. Mater.* **35**, 3300–3306 (2023).

28. Menzel, A. *et al.* Role of Carrier Gas Flowand Species Diffusion inNanowire Growth from Thermal CVD. *J. Phys. Chem. C* **116**, 5524–5530 (2012).

29. Chen, Z. *et al.* Photoluminescence study of polycrystalline CsSnI3 thin films: Determination of exciton binding energy. *J. Lumin.* **132**, 345–349 (2012).

30. Fang, H. H., Adjokatse, S., Shao, S., Even, J. & Loi, M. A. Long-lived hot-carrier light emission and large blue shift in formamidinium tin triiodide perovskites. *Nat. Commun. 2018 91* **9**, 243- (2018).